\documentclass[twocolumn,aps,prl,superscriptaddress,nofootinbib,floatfix,nobalancelastpage]{revtex4-2}  %
\pdfinfoomitdate=1\pdftrailerid{}\pdfsuppressptexinfo=-1
\usepackage{graphicx}
\usepackage{bm}
\usepackage{amsmath}
\usepackage{slashed}
\usepackage[utf8]{inputenc}
\usepackage[T1]{fontenc}
\usepackage[colorlinks,allcolors=blue]{hyperref}

\newcommand{\Za}{Z\alpha}

\newcommand{\nnBsixone}{185.41}
\newcommand{\nnBsix}{-546.9(2.4)}

\newcommand{\nnBfive}{-22.08}
\newcommand{\nnBfiveold}{5.80}
\newcommand{\nnBfiveoldlong}{5.797}
\newcommand{\nnDfive}{-27.873}
\newcommand{\nnUehwithout}{8.903}
\newcommand{\nnUehwith}{7.921}

\newcommand{\nnUehown}{7.924(4)}

\newcommand{\nnBzero}{-0.688\,333}
\newcommand{\nnBfour}{-13.159}
\newcommand{\nnBsixtwo}{-2.5216}
\newcommand{\nnBseventwo}{-23.78}
\newcommand{\nnBsevenone}{-4.88}
\newcommand{\nnFitfive}{-21.9(2)}

\newcommand{\nnFitsixone}{186.5(1.1)}
\newcommand{\nnFitsix}{-538(9)}
\newcommand{\nnChinew}{1.5}
\newcommand{\nnChiold}{17\,900}

\newcommand{\nnNoise}{3}

\newcommand{\nnFreeword}{seven}
\newcommand{\nnUnknowns}{sixteen}
\newcommand{\nnFitsixthree}{-1.17(2)}
\newcommand{\nnFitsixtwo}{-2.4(1)}

\newcommand{\nnNowbfive}{-22.1(3.3)}

\newcommand{\nnFirstbfive}{-17(4)}

\newcommand{\nnDnolim}{-21.9(4.9)}
\newcommand{\nnDfixed}{-21.9(4)}

\newcommand{\nnDpubfix}{0.4}
\newcommand{\nnDpubfree}{1.4}

\newcommand{\nnSiten}{0.02}
\newcommand{\nnSecseventy}{-5.334(8)}
\newcommand{\nnSharedlim}{0.4}
\newcommand{\nnPairlim}{0.8}

\newcommand{\nnSharedfreelim}{1.0}
\newcommand{\nnPairfreelim}{3.6}

\newcommand{\nnCarbon}{0.0069(15)}
\newcommand{\nnCarbonold}{-0.24}
\newcommand{\nnOncurve}{0.7}

\newcommand{\nnIons}{eighteen}
\newcommand{\nnLightestion}{hydrogen}
\newcommand{\nnLightestz}{1}
\newcommand{\nnAlonefive}{-21.6(8)}

\newcommand{\nnMisssi}{-17}

\newcommand{\nnBsixerr}{0.15}
\newcommand{\nnGlimit}{-1.03(1)}
\newcommand{\nnGfive}{-1.0255(1)}

\newcommand{\nnGsi}{1.995\,348\,957\,867(78)}

\newcommand{\nnGsiexp}{1.995\,348\,957\,595(102)}
\newcommand{\nnDsi}{2.7(1.3)}
\newcommand{\nnSigma}{2.1}
\newcommand{\nnSigmatwice}{1.6}

\newcommand{\nnDne}{-0.1(1.9)}
\newcommand{\nnThree}{0.7}

\newcommand{\nnTherr}{0.8}

\newcommand{\nnErrcalc}{0.4}
\newcommand{\nnSElow}{-5.0}
\newcommand{\nnSEhigh}{4.5}
\newcommand{\nnTrunc}{1.7}
\newcommand{\nnLbllong}{2.98}
\newcommand{\nnMassrec}{8.4}
\newcommand{\nnMassall}{11.5}
\newcommand{\nnMassSE}{5.0}

\newcommand{\nnMassnew}{0.000\,548\,579\,909\,060(15)}
\newcommand{\nnMolbefore}{34(34)}
\newcommand{\nnMolmass}{22(34)}

\newcommand{\nnMassabs}{6.3}

\newcommand{\nnMassotherabs}{1.9}

\newcommand{\nnRevised}{0.8}

\newcommand{\nnMissrest}{13}

\newcommand{\nnRadius}{0.021}
\newcommand{\nnRadiuspull}{nine}

\newcommand{\nnRecconst}{44.36}
\newcommand{\nnRecfive}{118.2}
\newcommand{\nnRecnext}{+0.08}

\newcommand{\nnRecfitFive}{-111(3)}

\newcommand{\nnMlog}{1.308(4)}
\newcommand{\nnMlogknown}{1.303}
\newcommand{\nnMeh}{-0.72(4)}
\newcommand{\nnEfive}{-2.13(4)}

\newcommand{\nnLonesum}{0.29}
\newcommand{\nnLone}{0.38}
\newcommand{\nnIrtwenty}{2}
\newcommand{\nnIreightythree}{16}

\newcommand{\nnSvpe}{0.29}
\newcommand{\nnThtwo}{0.78}
\newcommand{\nnThsvpe}{0.83}
\newcommand{\nnSigmasvpe}{2.3}
\newcommand{\nnLoopsown}{7.74}

\newcommand{\nnHide}{Most}

\newcommand{\nnTwofirst}{2.5}
\newcommand{\nnTwobetter}{one combined error}

\newcommand{\nnRecsetwo}{40.63}

\newcommand{\nnRecfivese}{111.829}

\newcommand{\nnGcrel}{1.3}
\newcommand{\nnMuondiff}{2.1}

\newcommand{\nnSupcurve}{S1}
\newcommand{\nnSuplogs}{S2}
\newcommand{\nnSupbare}{S3}
\newcommand{\nnSupfit}{S4}
\newcommand{\nnSupuehling}{S5}
\newcommand{\nnSuplbl}{S6}
\newcommand{\nnSupvp}{S7}
\newcommand{\nnSuprecoil}{S8}
\newcommand{\nnSupbudget}{S9}

\begin{document}

\title{Two-loop self-energy of the bound-electron $g$ factor from hydrogen to uranium}
\author{Andrzej Czarnecki}
\affiliation{Department of Physics, University of Alberta, Edmonton, Alberta T6G 2E1, Canada}
\author{Mariusz Puchalski}
\affiliation{Faculty of Chemistry, Adam Mickiewicz University, Pozna\'n, Poland}

\begin{abstract}
  We calculate the two-loop self-energy of the bound-electron $g$
  factor in two   independent ways: by expanding in the
  atomic number $Z$ around $Z=0$ to sixth order; and numerically,
  keeping all orders in $Z$, from \nnLightestion\ to uranium.  The
  results agree in light ions, where the two methods overlap. We also calculate new
  terms of nuclear recoil. Mainly because of them, the electron mass inferred from carbon decreases by
  $\nnMassabs\times10^{-15}$~u,
41\% of its previous
  uncertainty. For silicon the
  estimated theory error falls sevenfold; theory now exceeds
  experiment by \nnSigma\ combined errors.
\end{abstract}
\maketitle

\emph{Introduction.} A wall of the physics department in Seattle bears an engraved value of the electron's $g$ factor, $g/2=1.001\,159\,652\,188\,4(43)$ \cite{Boulware:cartouche}. Hans Dehmelt's group measured it there with a single electron in a trap; $g/2$ is the ratio of its spin-flip and cyclotron frequencies. He shared the 1989 Nobel Prize for developing such traps \cite{1562}. In precision, trapped electrons surpassed other methods by almost three orders of magnitude for $g$ \cite{Brown:1985rh} and by two for the electron's mass \cite{vanDyck}. The mass came from the cyclotron frequencies of electrons and carbon nuclei. But even at the temperature of liquid helium, quantum fluctuations and blackbody radiation kept the electron moving. This introduced a relativistic shift of its measured mass, a part in $10^9$. Relativistic shifts caused the main systematic error of the mass \cite{vanDyck}.

So for the mass one now traps a single electron bound to a nucleus \cite{Sturm:2014bla}. A carbon ion is $22\,000$ times heavier than the electron, so at the same energy this shift is as many times smaller. With other errors now dominant, the mass has gained almost two more orders of magnitude in precision \cite{Sturm:2014bla,Zatorski:2017vro,Mohr:2024kco}. The price to pay is a more complicated theory of $g$. One needs it because the measured ratio of the electron's spin-flip frequency to the ion's cyclotron frequency depends on both $g$ and the electron's mass. Here we improve this theory, above all the two-loop self-energy and the recoil of the nucleus, so that better measurements can make the mass another ten times more precise. The spectroscopy of molecular hydrogen ions now gives the mass at least as well \cite{Alighanbari:2025}. Comparing the two values tests quantum electrodynamics (QED) and probes for new physics. So do measurements of $g$ at many nuclear charges $Z$ \cite{Heisse:2023fjv,Sturm:2013hwa,Morgner:2023ghx}; a free electron offers only $Z=0$.

For a free electron $g$ exceeds Dirac's value of 2 by about $0.1\%$, because the electron emits and reabsorbs photons. Each such photon adds a loop to the Feynman diagrams and a factor of order $\alpha/\pi$, where $\alpha\approx1/137$. In an ion the field of $Z$ protons binds the electron with the strength $\Za$, $0.1$ in silicon and $0.7$ in uranium, and changes $g$. An expansion in $\Za$ works best for light ions, a calculation to all orders for heavy ones, because in light ions large terms nearly cancel.
With one loop, the two methods agree for $g$ \cite{Pachucki:2017xfd,Yerokhin:2017sfg}. With two, they disagreed for hydrogen's energy \cite{Yerokhin:2024cyw} until order $(\Za)^6$ was complete \cite{Czarnecki:2026}.

\begin{figure}[t]
\includegraphics[width=\columnwidth]{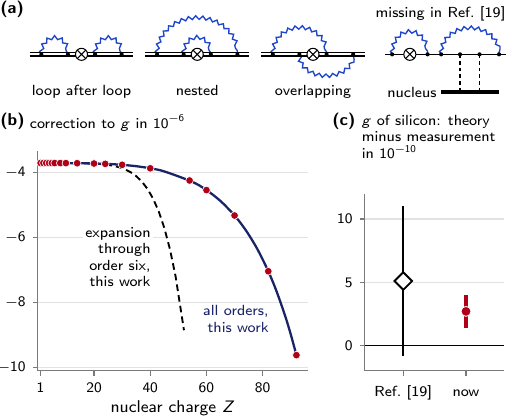}
\caption{(a) Two-loop self-energy diagrams. Double lines denote the bound electron and wavy lines photons. Magnetic field (crossed circle) acts on each electron line in turn. At right is the normalization term missing in Ref.~\cite{Czarnecki:2017kva}, with a free electron (single line) and photons from the nucleus (dashed). (b)~All orders in $\Za$ (dots joined by a fit) and the expansion through $(\Za)^6$ (dashed). (c)~The full prediction for $^{28}$Si$^{13+}$ in Ref.~\cite{Czarnecki:2017kva} (open diamond) and here. The bars combine the estimated errors of theory and measurement.}
\label{fig:one}
\end{figure}

For $g$ at two loops, most diagrams with a closed electron loop are known to all orders in the binding of the external electron \cite{Yerokhin:2013qma,Debierre:2020zey}. The diagrams without one, the two-loop self-energy [Fig.~\ref{fig:one}(a)], are the hardest to calculate. Their expansion is known through order $(\Za)^4$ \cite{Pachucki:2005px}. One of us and collaborators published order $(\Za)^5$ \cite{Czarnecki:2017kva}, which we correct here. They assigned to the higher orders in silicon an uncertainty of $5.8\times10^{-10}$, almost six times the error of the measurement.
To all orders in $\Za$ the complete self-energy was known for tin only, with an error of $0.5\%$ \cite{Sikora:2024agc}, and parts for others \cite{Sikora:2018zda,Yerokhin:2025ewv}. We reach $0.01\%$ from hydrogen to uranium.

\begin{figure}[t]
\includegraphics[width=\columnwidth]{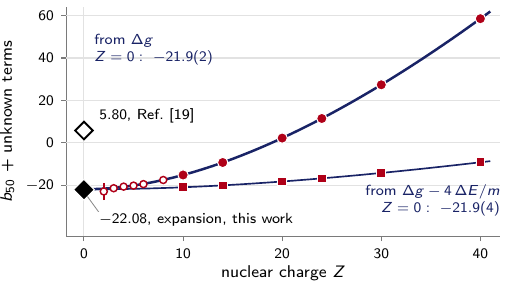}
\caption{Testing $b_{50}$. Circles show $\Delta g$ less its known terms except $b_{50}$, divided by $(\alpha/\pi)^2(\Za)^5$. Squares show the same for $\Delta g-4\Delta E/m$; from $\Delta E$, the self-energy in zero field, the known terms through order seven are subtracted (order five from Ref.~\cite{Dowling:2009md}). Both fits use our order six. Near $Z=0$ only $b_{50}$ remains, so the lines must end at its value: $\nnBfive$ in our expansion (filled diamond), $\nnBfiveold$ in Ref.~\cite{Czarnecki:2017kva} (open). The fits omit the open circles ($Z=1$, with an error of 25, is not shown). \nnHide\ symbols hide the errors.}
\label{fig:join}
\end{figure}

\emph{Main results.} We calculate the $1s$ two-loop self-energy in two   independent ways. It changes the $g$ factor by
\begin{equation}
\Delta g=2\big(\tfrac\alpha\pi\big)^2(\Za)^4F(\Za)=\big(\tfrac\alpha\pi\big)^2\sum_{n,k}b_{nk}(\Za)^nL^k,
\label{eq:F}
\end{equation}
where $L=\ln[(\Za)^{-2}]$. We complete a new order of the expansion, $(\Za)^6$, by calculating $b_{61}$ and $b_{60}$ and deriving $b_{63}$ and $b_{62}$. The coefficient $b_{50}$ of $(\Za)^5$ in Ref.~\cite{Czarnecki:2017kva} is incorrect. We find
\begin{equation}
\begin{gathered}
b_{50}=\nnBfive,\quad b_{61}=\nnBsixone,\quad b_{60}=\nnBsix,\\
b_{63}=-\tfrac{32}{27},\quad b_{62}=\tfrac{65}{27}-\tfrac{64}9\ln2=\nnBsixtwo,
\end{gathered}
\label{eq:coef}
\end{equation}
where Ref.~\cite{Czarnecki:2017kva} has $b_{50}=\nnBfiveold$. We also calculate the correction to all orders in $\Za$, for \nnIons\ nuclear charges, from \nnLightestion\ ($Z=\nnLightestz$) to uranium ($Z=92$) [Fig.~\ref{fig:one}(b), Table~\ref{tab:F}, and Ref.~\cite{b60:supp}]. Neither calculation uses the other as input. Their comparison uncovered numerical errors in the all-order values (Sec.~\nnSupbare). The corrected results agree where they overlap, in light ions (Fig.~\ref{fig:join}). A fit gives most other charges \cite{b60:supp}. We also correct the published light-by-light terms (End Matter). For $^{28}$Si$^{13+}$ theory now predicts
\begin{equation}
g=\nnGsi,
\label{eq:si}
\end{equation}
with a seventh of the error of Ref.~\cite{Czarnecki:2017kva}. The measured value is lower by $\nnDsi\times10^{-10}$ [Fig.~\ref{fig:one}(c)].

\emph{Definitions.} We set $\hbar=c=1$ and quote estimated standard deviations; numbers without one are rounded. In $\Delta g$ the nucleus is an infinitely heavy point charge. The size of a real nucleus lowers $|\Delta g|$ by $4\%$ in uranium, where a comparison with a measurement has to include it. In silicon this effect on $\Delta g$ is negligible (Sec.~\nnSupcurve\ of Ref.~\cite{b60:supp}).
For a free electron the self-energy coefficient is $b_{00}=\nnBzero$ \cite{Jegerlehner:2009ry}. Binding multiplies it by $1+(\Za)^2/6$ to leading order \cite{Eides:1997sq}, so $b_{20}=b_{00}/6$. Also known are $b_{41}=28/9$ and $b_{40}=\nnBfour$ \cite{Pachucki:2005px}. The other coefficients through order six vanish. For the fits below we calculate $b_{72}=\nnBseventwo$ and $b_{71}=\nnBsevenone$ (Sec.~\nnSuplogs).

\emph{Expansion.} The electron has mass $m$, momentum of order $\Za\,m$ and binding energy of order $(\Za)^2m$. We separate these scales with the method of regions \cite{Tkachov:1997gz,Czarnecki:1996nr,Beneke:1997zp}: in each region of the loop momenta we expand in the ratios that are small there, and we integrate over all momenta in $d$ spatial dimensions. Single regions can diverge at $d=3$. The divergences cancel in the sum; between regions of different scales they leave logarithms of $\Za$.
Order six has four regions. In three of them a photon has an energy like that of the binding, or a momentum transfer is of order $\Za\,m$. There we use nonrelativistic QED \cite{Jentschura:2005xu}: what happens at distances of order $1/m$ becomes an interaction at one point. In the fourth region both loop momenta and the momenta of the three photons from the nucleus are of order $m$. The amplitude for forward scattering on the nucleus, times the density of the electron there, gives the energy shift. Its part linear in the magnetic field gives the change of $g$. We integrate numerically over the loops for selected momentum transfers, interpolate, and integrate over the transfers. Cancellations in this integration dominate the error of $b_{60}$. Two other interpolations and a Monte Carlo integration, with the same expansion at small momenta, change $b_{60}$ by $0.8$, 3, and $-1.5$; its error is $2.4$ (Sec.~\nnSuplogs).
Two derivations of $b_{63}$ and $b_{62}$ agree.

\emph{The missing term.} Before and after it scatters on the nucleus, the electron can be accompanied by a virtual photon. This changes the normalization of the scattering amplitude: each external electron line contributes the square root of the residue, the coefficient of the pole in the full electron propagator. The magnetic field changes both the residue and the electron wave function. Reference~\cite{Czarnecki:2017kva} included only the change of wave function. Figure~\ref{fig:one}(a), right, shows the omitted product. In order five the divergences cancel even without it, so they gave no warning. In order six they cancel only with it.

The missing term is a product of two one-loop quantities. The first is the one-loop self-energy shift of the $1s$ level, in zero magnetic field, from two photons with momenta of order $m$ exchanged with the nucleus, $E_5=(\frac{139}{32}-2\ln2)\,\alpha(\Za)^5m$ \cite{Pachucki:2017xfd}. The second is the change of the residue linear in the field, $(3\alpha/\pi)\,e\bm\sigma\cdot\bm B/4m^2$ in all covariant gauges (Sec.~\nnSuplogs). Here $e<0$ is the electron's charge and $\bm\sigma/2$ its spin. Since the spin energy is $-g\,e\bm\sigma\cdot\bm B/4m$, the product changes $g$ by $-(3\alpha/\pi)E_5/m$. In units of $(\alpha/\pi)^2(\Za)^5$ this is
\begin{equation}
\Delta b_{50}=-3\pi\left(\tfrac{139}{32}-2\ln2\right)=\nnDfive .
\label{eq:missing}
\end{equation}
Without it, our calculation gives the $\nnBfiveoldlong$ of Ref.~\cite{Czarnecki:2017kva}; with it, $b_{50}$ in Eq.~(\ref{eq:coef}). A second derivation, blind to both results, gives $b_{50}=-22.076(3)$ and recovers Eq.~(\ref{eq:missing}) separately. In silicon the missing term is $\nnMisssi\times10^{-10}$; the orders beyond five, $+\nnMissrest\times10^{-10}$, compensate most of it (End Matter).

\emph{All orders.} A homogeneous magnetic field $B$ along $z$ adds $\lambda(\bm r\times\bm\alpha)_z$ to the Hamiltonian of the electron, with $\lambda=|e|B/2$ and the Dirac matrices $\bm\alpha$. If the two-loop self-energy shifts the energy of the $1s$ state with $J_z=+\frac12$ by $\Delta E(\lambda)$, then
\begin{equation}
\Delta g=2m\,\frac{d\,\Delta E}{d\lambda}\Big|_{\lambda=0}.
\label{eq:der}
\end{equation}
Our first program uses the method developed for the energy \cite{Yerokhin:2024cyw,Yerokhin:2025kol} and adds one interaction with the magnetic field in every possible place.
A loop can diverge at large momenta only if the electron in it interacts at most once with the nucleus or the magnetic field. We group the terms by how many loops can diverge: two, one, or none. We calculate the divergent loops in momentum space, where renormalization removes the divergences. For the rest we integrate over electron coordinates and extrapolate the sum over electron angular momenta.

In a light ion these groups of terms nearly cancel, and the sum over the angular momentum converges slowly. So for $Z\le40$ we wrote a second program. It avoids these large terms, and its sum includes many more angular momenta. Table~\ref{tab:F} uses the second program up to $Z=40$ and the first from $Z=54$ on. The two programs share some functions, integration points, and $\Delta E(0)$, but integrate and sum separately. At $Z=14$ to 30 the first one gave lower values, by up to \nnTwofirst\ combined errors: its sums ended too early, and it integrated too coarsely over low photon energies. With both mistakes repaired, the programs agree within \nnTwobetter\ (Sec.~\nnSupbare).

The error of the second program combines the changes of $F$ with finer integration, longer sums, and other extrapolations. As a precaution against errors that all runs share, we doubled it after seeing the first sums (Sec.~\nnSupfit).

For heavy ions a third program, written from published papers alone, calculates the terms with neither loop divergent. For the other terms and the loop-after-loop diagram [Fig.~\ref{fig:one}(a)] we use published values \cite{Sikora:2018zda,Yerokhin:2025ewv,Sikora:2024agc}. At $Z=70$ their sum gives $\Delta g=\nnSecseventy\times10^{-6}$, consistent with Table~\ref{tab:F} within the error of the third program. Our result for tin will be published separately.
Two other calculations for ions from neon to uranium, one of them based on the third program, were made without knowledge of our values. They agree with Table~\ref{tab:F} within their errors of $0.1\%$ to $0.5\%$, too large to test the excess of theory in silicon (Sec.~\nnSupbare).

\begin{table}[t]
\caption{The two-loop self-energy correction to $g$ to all orders in $\Za$, for a point nucleus and $1/\alpha=137.035\,999\,177$. Last column: $\Delta g$ less its expansion through order $(\Za)^6$, with the error of $b_{60}$ included. We omit it for $Z\ge54$, where it exceeds $|\Delta g|$.}
\label{tab:F}
\begin{ruledtabular}
\begin{tabular}{rlll}
$Z$ & \multicolumn{1}{c}{$F$} & \multicolumn{1}{c}{$\Delta g\times10^{6}$} & \multicolumn{1}{c}{remainder $\times10^{10}$}\\
\hline
6 & $-93675.801(3)$ & $-3.71496429(12)$ & $0.0069(15)$ \\
8 & $-29645.8681(14)$ & $-3.71574880(18)$ & $0.068(5)$ \\
10 & $-12146.2821(8)$ & $-3.7167692(2)$ & $0.37(2)$ \\
14 & $-3164.3576(4)$ & $-3.7198029(5)$ & $4.46(15)$ \\
20 & $-761.5941(3)$ & $-3.7287715(15)$ & $58.7(13)$ \\
24 & $-368.3781(3)$ & $-3.739908(3)$ & $215(4)$ \\
30 & $-152.0826(3)$ & $-3.769526(7)$ & $1037(14)$ \\
40 & $-49.4859(3)$ & $-3.87654(2)$ & $7693(80)$ \\
54 & $-16.3379(14)$ & $-4.2510(4)$ &  \\
60 & $-11.4615(9)$ & $-4.5454(4)$ &  \\
70 & $-7.2497(6)$ & $-5.3264(5)$ &  \\
82 & $-5.0882(5)$ & $-7.0395(7)$ &  \\
92 & $-4.3868(4)$ & $-9.6166(8)$ &  \\
\end{tabular}
\end{ruledtabular}
\end{table}

\emph{All orders and the expansion agree.} When all other known terms are subtracted, the all-order values tend to our $b_{50}=\nnBfive$ at small $Z$ and miss the $\nnBfiveold$ of Ref.~\cite{Czarnecki:2017kva} (Fig.~\ref{fig:join}). In carbon ($\Za=0.04$) only $\nnCarbon\times10^{-10}$ is left beyond order six; with $\nnBfiveold$ it would be $\nnCarbonold\times10^{-10}$, almost three times as large as order six.

Our first test is the fit in Fig.~\ref{fig:join}. It continues the expansion to order ten, because the orders beyond six matter already in neon (Table~\ref{tab:F}). This brings \nnUnknowns\ unknown coefficients from $b_{70}$ on, more than the values for ten ions ($10\le Z\le82$; uranium came later) can determine. So we penalize large coefficients by adding $(b_{pk}/w)^2$ to $\chi^2$ for each unknown term $b_{pk}(\Za)^pL^k$. For $b_{70}$ we try $w=400$, 800, 1600, and 2000, up to about four times the largest known coefficient (Sec.~\nnSupfit). With $w=1600$ the fit has in effect \nnFreeword\ free parameters, so independent errors of the quoted sizes would contribute $\chi^2\approx\nnNoise$. We find only $\nnChinew$ with our coefficients and $\nnChiold$ with $b_{50}=\nnBfiveold$.

With one coefficient of Eq.~(\ref{eq:coef}) free at a time, the fit gives
\begin{equation}
\begin{gathered}
b_{50}=\nnFitfive,\enspace b_{61}=\nnFitsixone,\enspace b_{60}=\nnFitsix,\\
b_{63}=\nnFitsixthree,\enspace b_{62}=\nnFitsixtwo,
\end{gathered}
\label{eq:free}
\end{equation}
averaged over the four choices of $w$; the errors include their spread. These estimates agree with Eq.~(\ref{eq:coef}) but are strongly correlated: with $b_{50}$, $b_{61}$, and $b_{60}$ all free, the fit hardly determines the last two. The fits leave out $Z\le8$. The values there agree with them within $\nnOncurve$ combined errors (open circles in Fig.~\ref{fig:join}). A fit to these light ions alone needs no penalties, because few unknown terms matter: with only $b_{50}$, $b_{70}$, and a term $(\Za)^8$ free, it gives $b_{50}=\nnAlonefive$.

The second test does not need our $b_{61}$ and $b_{60}$. It uses the energy $\Delta E$ calculated for the same ions \cite{own:energy}, which shares numerical inputs with $\Delta g$. In leading order in $\Za$, a weak, mass-independent contact potential $C\delta^3(\bm r)$ changes $g$ by $4/m$ times the shift of the energy \cite{Karshenboim:2005yf}. In order six the two loops act mostly like such a potential, so the sixth-order coefficients are much smaller in $\Delta g-4\Delta E/m$. With the coefficient of $L$ and the constant of order six free, this test gives $b_{50}=\nnDnolim$; with our values for them, $\nnDfixed$ (Fig.~\ref{fig:join}). The published energies \cite{Yerokhin:2025kol}, which lie up to two of their errors above ours, change them by $\nnDpubfree$ and $\nnDpubfix$ (Sec.~\nnSupfit).

\begin{figure*}[t]
\includegraphics[width=\textwidth]{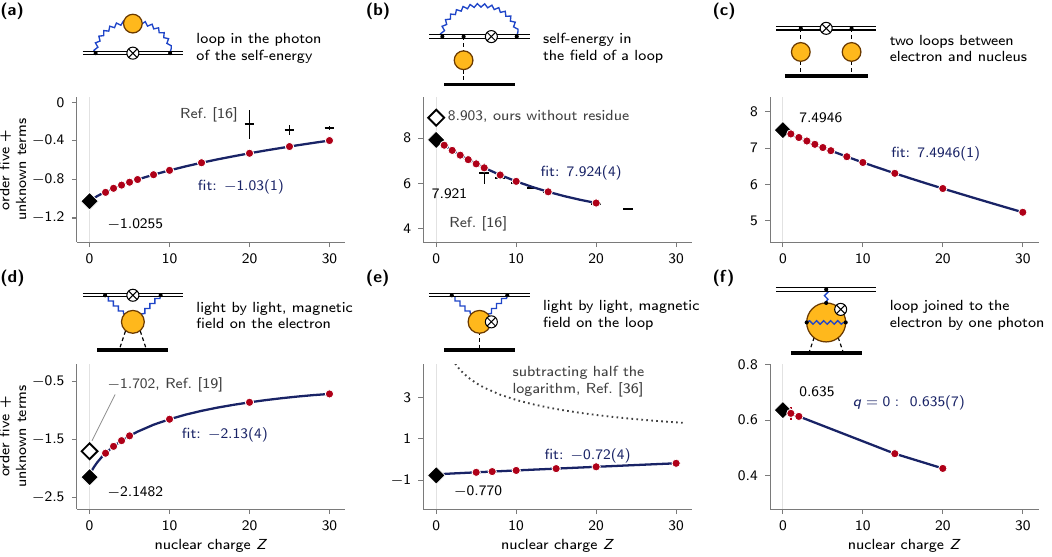}
\caption{Two-loop corrections with a closed electron loop (disc); one diagram of each kind is drawn. In (f) the magnetic field acts on the loop, and a single photon joins the loop to the electron. Each diagram of kind (f) has a further photon or a second loop; the one drawn has a photon inside the loop. Circles show our numerical corrections, in (f) together with those of Ref.~\cite{Debierre:2020zey}, less the known terms other than the constant of order five, in units of $(\alpha/\pi)^2(\Za)^5$. At $Z=0$ that constant remains; filled diamonds show its value from the expansion. In (a)--(e) we fit it to all circles, including $Z=1$ in (a) (error $0.3$) and $Z=40$ in (e), which are not shown. Each line shows one of these fits. In (f) the line only joins the points. As $Z\to0$, the momentum $q$ of the photon to the electron vanishes, so the end of the line follows from the loops at $q=0$. There our values for loops with an inner photon or a second loop and those of Ref.~\cite{Debierre:2020zey} for the other diagrams add up to $0.635(7)$; the known value is $0.635$ \cite{Czarnecki:2017kva}. The open diamond in (b) is our result without the change of residue, in (d) that of Ref.~\cite{Czarnecki:2017kva}. For the dotted line in (e) we subtract only half the logarithm, as in Ref.~\cite{Czarnecki:2020kzi}. Crosses (short bars for small errors) show Ref.~\cite{Yerokhin:2013qma}, in (b) for extended nuclei. We treat the electron to all orders in $\Za$ and the closed loop to lowest order in the nuclear field.}
\label{fig:loops}
\end{figure*}

A third test singles out the missing term [Fig.~\ref{fig:loops}(b), Sec.~\nnSupuehling]. A closed electron loop modifies the Coulomb potential of the nucleus (vacuum polarization), and this changes the one-loop self-energy. The same change of residue multiplies the amplitude for scattering on the modified potential. In the units of $b_{50}$, the coefficient of order five of this correction is $\nnUehwith$ with this term and $\nnUehwithout$ without it. A fit to our all-order values of the correction for $Z=1$ to 20 gives $\nnUehown$.

\emph{Limits of the comparison.} We fixed Eq.~(\ref{eq:coef}) before any all-order result of ours. We knew that with order six the missing term improved the agreement with the measured $g$ of silicon, but included it because of its derivation and because order six is finite only with it (Sec.~\nnSupfit). Besides the two mistakes above, the comparison with the expansion revealed one in the first program, in silicon, and one in the second, in hydrogen (Sec.~\nnSupfit).
Before these corrections our first values for $Z=14$, 20 and 30 gave $b_{50}=\nnFirstbfive$ with our $b_{61}$ and $b_{60}$; today's values there give $\nnNowbfive$. An error smooth in $Z$ can partly escape these tests (see below).

\begin{table}[b]
\caption{Contributions to $g$ of $^{28}$Si$^{13+}$ that have changed since Ref.~\cite{Czarnecki:2017kva}, in units of $10^{-10}$. Each line contains the orders in $\Za$ beyond the one given (blank: all orders). A dash means not included. We omit changes below $0.05$ and the electron loops that stayed the same, $+7.73$ \cite{Yerokhin:2013qma}. The last line compares both theories with today's measured value and includes its error, $1.0$.}
\label{tab:si}
\begin{ruledtabular}
\begin{tabular}{lcrrr}
 & Beyond & \multicolumn{1}{c}{Ref.~\cite{Czarnecki:2017kva}} & \multicolumn{1}{c}{Now} & Change\\
\hline
Two-loop self-energy & $(\Za)^4$ & $+3.5$ & $-0.6$ & $-4.1$ \\
Two-loop light by light & $(\Za)^4$ & $-0.6$ & $+3.0$ & $+3.6$ \\
One-loop recoil & $(\Za)^2$ & -- & $-1.3$ & $-1.3$ \\
Other loops that change & $(\Za)^4$ & $-0.1$ & $-0.3$ & $-0.2$ \\
Nucleus: size, excitation &  & $+204.7$ & $+204.4$ & $-0.3$ \\
Loops of muons, hadrons & $(\Za)^2$ & -- & $-0.1$ & $-0.1$ \\
\hline
\multicolumn{2}{l}{Theory minus measurement} & $5.1(5.9)$ & $2.7(1.3)$ & $-2.4$ \\
\end{tabular}
\end{ruledtabular}
\end{table}

\emph{Silicon.} The experiment gives the ratio $R$ of the electron's spin-flip frequency to the ion's cyclotron frequency \cite{Sturm:2013hwa}, later revised \cite{Mohr:2015ccw} (by $-\nnRevised\times10^{-10}$ in $g$). It determines $g=2R(Z-1)m/M_{\rm ion}$, where $M_{\rm ion}$ is the ion's mass. With the electron mass $m$ from the same kind of measurement in carbon \cite{Sturm:2014bla,Mohr:2024kco} and our theory for carbon, we find $g=\nnGsiexp$ (Sec.~\nnSupbudget).

Table~\ref{tab:si} shows what has changed in the theory since Ref.~\cite{Czarnecki:2017kva}. In the self-energy the orders beyond $(\Za)^4$ nearly cancel: orders five and six give $\nnSElow\times10^{-10}$, and the higher ones $+\nnSEhigh\times10^{-10}$ (Table~\ref{tab:terms}). Without the orders beyond six, theory would lie $\nnTrunc\times10^{-10}$ below the measured value.
The other large change comes from light-by-light scattering, where at least four photons, or three and the field, meet in a closed loop [Fig.~\ref{fig:loops}(d)--(f)]. Beyond order $(\Za)^4$ \cite{Czarnecki:2016lzl} it contributes $+\nnLbllong(3)\times10^{-10}$, mainly from a term proportional to $(\Za)^5L$. Reference~\cite{Czarnecki:2017kva} lacks this term, and Ref.~\cite{Czarnecki:2020kzi} has half of it. Two independent calculations, one without (f), agree with ours (End Matter).
We also include recoil, other closed loops (End Matter), a new calculation of nuclear size effects, virtual excitation of the nucleus \cite{Cakir:2020xtz}, and muon and hadron loops \cite{Belov:2016drs,Dizer:2023opk}.

The estimated theory error, $\nnTherr\times10^{-10}$, combines two parts in quadrature. In units of $10^{-10}$ the calculated terms contribute $\nnErrcalc$, mostly from the size of the nucleus; an unexplained difference of $\nnSvpe$ from Ref.~\cite{Yerokhin:2013qma} for the loop of Fig.~\ref{fig:loops}(a) would add little to the total error (End Matter). The other part, $\nnThree$, is a rough estimate of three loops beyond order $(\Za)^2$: the value that Refs.~\cite{Morgner:2023ghx,Sikora:2024agc} estimate for tin, 110, scaled with $(\Za)^4$, the first of these orders (Sec.~\nnSupbudget). If this part is doubled, the excess of theory is \nnSigmatwice\ times the combined error.

We find no sign that an error of our self-energy causes the excess. If all values of $\Delta g$ share an error proportional to one term of the expansion, it usually grows fast with $Z$. So independent calculations at higher $Z$, with the fit, limit it to $\nnSharedlim\times10^{-10}$ in silicon, or to $\nnSharedfreelim\times10^{-10}$ if $b_{50}$, $b_{61}$, and $b_{60}$ are free as well ($2\sigma$, Sec.~\nnSupfit). For two such terms, which can partly cancel, the limits are $\nnPairlim$ and $\nnPairfreelim\times10^{-10}$; only the last is larger than the excess.
An error in silicon alone would show when the other nine ions predict its self-energy: with the same coefficients free, they reproduce our value within $\nnSiten\times10^{-10}$.
The size of the nucleus cannot explain the excess either: the radius would have to be $\nnRadius$~fm smaller, \nnRadiuspull\ times its error. At \nnSigma\ combined errors we see no compelling evidence against QED.
Silicon now tests the QED binding corrections to 22 parts per million; neon had reached 84 \cite{Heisse:2023fjv}.
In neon our theory minus measurement \cite{Heisse:2023fjv} is $\nnDne\times10^{-10}$, but an unknown contribution that explains silicon and grows like $Z^4$ or faster would be smaller than this error.

\emph{Electron mass.} The measurement in carbon gives the electron's mass with a relative error of $28\times10^{-12}$ \cite{Mohr:2024kco}; our theory contributes $\nnGcrel\times10^{-12}$. In a measurement ten times better the choice of the carbon radius will matter: the one from muonic atoms \cite{Muller:2025uhm} would raise the mass by $\nnMuondiff\times10^{-12}$ (Sec.~\nnSupbudget). With our $g$ in place of the one printed in Ref.~\cite{Mohr:2024kco}, the mass from carbon falls by a fraction $\nnMassall\times10^{-12}$, $0.4$ of its error, to $\nnMassnew$~u. This brings it closer to the mass from molecular hydrogen ions \cite{Alighanbari:2025}: the difference falls from $\nnMolbefore$ to $\nnMolmass\times10^{-12}$. Of our change, the two-loop self-energy beyond order four causes $\nnMassSE\times10^{-12}$ and the recoil of the nucleus, whose mass is $M$, $\nnMassrec\times10^{-12}$; other terms subtract $\nnMassotherabs\times10^{-12}$. With one loop, the earlier theory included the recoil only in leading order, $-(\alpha/3\pi)(\Za)^2m/M$ \cite{Eides:1997sq,Eides:2010gi}. We include it to all orders in $\Za$, for the electron's self-energy and for a closed loop in a photon exchanged with the nucleus (End Matter). To first order in $m/M$, the next two orders are
\begin{equation}
\delta g=\frac{\alpha m}{\pi M}(\Za)^4\Big[{-\tfrac{40}3}L+\nnRecconst+\Za(2.16L-\nnRecfive)\Big].
\label{eq:rec}
\end{equation}

\emph{Conclusion.} Two   independent calculations of the two-loop self-energy agree where they overlap, in light ions. In silicon this correction no longer limits theory; three-loop terms now do. A more precise measurement can show whether the excess of theory over experiment persists. In carbon our theory is ready for a measurement ten times more precise. The free-electron value on the wall in Seattle has already been improved by a factor of 33 \cite{Fan:2022eto}. In view of such progress, engraving any value of $g$ in a wall would be risky.

\begin{acknowledgments}
We thank Kirill Melnikov for sharing his private code SHELL3 (for the expansion) and Andrey V. Volotka for sharing his code with us. We acknowledge Polish high-performance computing infrastructure PLGrid (Lem cluster at the WCSS centre in Wroc{\l}aw and Helios cluster at the Cyfronet center in Krak\'ow) for providing computer facilities and support within computational grants PLG/2026/020320, PLG/2026/020239, and PLG/2026/020306. We acknowledge a computing grant from Pozna\'nskie Centrum Superkomputerowo-Sieciowe (PCSS). This research was supported by the Natural Sciences and Engineering Research Council of Canada (NSERC) and by the National Science Centre, Poland, under Grant No.~2019/34/E/ST4/00451, and was enabled in part by support provided by Calcul Qu\'ebec (calculquebec.ca) and the Digital Research Alliance of Canada (alliancecan.ca).
\end{acknowledgments}

\emph{Data availability.} The data are in Ref.~\cite{b60:supp}, except those of $\Delta E$ and of the recoil to all orders, which will be published separately.

\emph{AI use disclosure.} We used ChatGPT and Codex (OpenAI, GPT-6.3 Astra) and Claude (Anthropic, Opus~5.5 and~5.6 and Fable~5.2) for derivations, programming, numerical calculations, data analysis, figures, and drafting the text. Separate AI agents made the calculations that we call blind or independent.

\bibliography{b60}

\section*{End Matter}

\begin{table}[b]
\caption{Contributions to $g$ beyond $(\Za)^4$, in $10^{-10}$. ``Higher'' is the remainder from Table~\ref{tab:F}. The sum comes from the calculation to all orders, so the error of $b_{60}$ ($\nnBsixerr$ in silicon) does not affect it.}
\label{tab:terms}
\begin{ruledtabular}
\begin{tabular}{lrrrrrr}
 & \multicolumn{5}{c}{Two-loop self-energy} & Light\\
Ion & $b_{50}$ & $b_{63},b_{62}$ & $b_{61},b_{60}$ & Higher & Sum & by light\\
\hline
$^{12}$C$^{5+}$ & $-0.19$ & $-0.15$ & $0.23$ & $0.007$ & $-0.10$ & $0.06$ \\
$^{20}$Ne$^{9+}$ & $-2.46$ & $-1.95$ & $3.45$ & $0.37$ & $-0.59$ & $0.63$ \\
$^{28}$Si$^{13+}$ & $-13.26$ & $-10.12$ & $18.34$ & $4.46$ & $-0.58$ & $2.98$ \\
\end{tabular}
\end{ruledtabular}
\end{table}

Sections~\nnSuplbl\ to \nnSuprecoil\ of Ref.~\cite{b60:supp} have the values behind the results below.

\emph{Light by light in silicon.} In most of these diagrams two photons connect the electron with a closed loop. If the magnetic field acts on the electron [Fig.~\ref{fig:loops}(d)], they start in order five. We calculated the coefficient again and find $-2.1482(1)$, in units of $(\alpha/\pi)^2(\Za)^5$, where Ref.~\cite{Czarnecki:2017kva} has $-1.7020$. Both contain $-1.5446$, four times the known term in the Lamb shift; the rest is $-0.1574$ there and $-0.6036$ here. If we leave the momentum transferred by the magnetic field out of the closed loop and reverse one sign, we get the published value (Sec.~\nnSuplbl). If the field acts on the loop [Fig.~\ref{fig:loops}(e)], they start in order four, and their coefficient in order five is $\frac{56\pi}{135}L-0.770$. The logarithm is the sum of two equal terms, of which Ref.~\cite{Czarnecki:2020kzi} has one. A blind derivation gives the same three coefficients. Diagrams with one photon between electron and loop [Fig.~\ref{fig:loops}(f)] \cite{Czarnecki:2017kva,Debierre:2020zey} add $\nnLone\times10^{-10}$ in order five and $\nnLonesum\times10^{-10}$ in all, about a third of the error of our prediction.

We treat the bound electron to all orders in $\Za$. The loop interacts with the nucleus twice in (d) and once in (e). In a test in silicon, further nuclear interactions change the full terms (d) and (e) by $0.15\%$ and $0.01\%$, respectively (Sec.~\nnSuplbl). We allow $0.2\%$ of each, about $0.01\times10^{-10}$ in all. Fits to our values, with one coefficient of order five free at a time, give $\nnEfive$ for $-2.1482$, $\nnMlog$ for $\frac{56\pi}{135}=\nnMlogknown$, and $\nnMeh$ for $-0.770$. So they exclude half of the logarithm. If order six contains $L$ only to the first power, as in the energy \cite{Czarnecki:2016lzl}, they do so even when $-0.770$ is free as well, and they exclude $-1.7020$, too. Two programs agree within $0.6\%$ at $Z=10$ and 20 for (d) and from $Z=5$ to 40 for (e); the other values come from one program.

In silicon (d) and (e) give $2.691\times10^{-10}$ beyond order four. A blind calculation gives $2.683(39)\times10^{-10}$, a check to $1.5\%$. For (d)--(f) together we use $2.98(3)\times10^{-10}$. Another independent calculation gives $2.99(20)\times10^{-10}$ before comparison and $2.98(9)\times10^{-10}$ after further runs. All three keep only the fewest possible interactions of the loop with the nucleus.

\emph{A closed loop in the photon line.} Three programs, one of them independent, agree within their errors for Fig.~\ref{fig:loops}(a) (Sec.~\nnSupvp). The field changes the wave function of the electron, its propagator inside the self-energy, and its energy. In the first of these three parts our values are smaller than those of Ref.~\cite{Yerokhin:2013qma}, by \nnIrtwenty\% at $Z=20$ and \nnIreightythree\% at $Z=83$. We do not know why. Without the closed loop our programs give the published values of this part within $0.005\%$ \cite{Yerokhin:2004zz}, and with the loop the published energies within $0.01\%$ \cite{Yerokhin:2008}. The sum of the other two parts agrees with Ref.~\cite{Yerokhin:2013qma} in all published digits (four). Our coefficient of order five is $\nnGfive$; a fit to the all-order values, not blind, gives $\nnGlimit$ (Sec.~\nnSupvp). With the values of Ref.~\cite{Yerokhin:2013qma} in place of ours, $g$ of silicon would be higher by $\nnSvpe\times10^{-10}$, and theory would exceed experiment by \nnSigmasvpe\ combined errors. Our error does not include this difference, because the tests above support our values; with it, $\nnThtwo\times10^{-10}$ would become $\nnThsvpe\times10^{-10}$. The line ``Other loops that change'' of Table~\ref{tab:si} contains this change, $-\nnSvpe\times10^{-10}$, and one of $+0.04\times10^{-10}$ from the two-loop vacuum polarization [Fig.~\ref{fig:loops}(c)]. For the loops that stayed the same, $+7.73\times10^{-10}$ in Ref.~\cite{Yerokhin:2013qma}, our programs give $+\nnLoopsown\times10^{-10}$ with a point nucleus (Secs.~\nnSupuehling\ and \nnSupvp).

\emph{Recoil of the nucleus.} At order $\alpha(\Za)^4m/M$ only small momentum transfers to the nucleus contribute. We can therefore take the interactions at one point from Ref.~\cite{Pachucki:2005px} and include nuclear motion in their matrix elements. Two derivations of the self-energy term share this input. A third, blind to the result, derives these interactions too and agrees. The self-energy gives the constant $\nnRecsetwo$. Vacuum polarization adds $\frac{56}{15}$, which also follows from Eq.~(14) of Ref.~\cite{Karshenboim:2018} if the particle in the loop has the mass of the bound one. The sum is the constant $\nnRecconst$ of Eq.~(\ref{eq:rec}).

Known results test order five, where the nucleus can exchange two momenta of order $m$ with the electron. Without recoil our calculation recovers the known corrections to the energy and $g$ \cite{Pachucki:2017xfd}. With recoil but without the magnetic field it recovers the known correction to the energy [Eq.~(63) of Ref.~\cite{Mohr:2024kco}].

Our all-order results, to be published separately, test Eq.~(\ref{eq:rec}). Of the constant $-\nnRecfive$ the self-energy contributes $-\nnRecfivese$, and a fit to its all-order values gives $\nnRecfitFive$ (Sec.~\nnSuprecoil). We take the higher orders from this calculation, $\nnRecnext\times10^{-10}$ in silicon.

\end{document}